\documentclass[aps,superscriptaddress]{revtex4-2}
\usepackage{amsmath,amssymb,graphicx,subcaption,slashed,hyperref,color,braket}
\begin{document}

\title{Production Rate for Polarised Dileptons from Quark-Gluon Plasma}

\author{Moulindu Kundu}
\email{moulindu.kundu10@e-uvt.ro}
\affiliation{Department of Physics, West University of Timișoara, Bd. Vasile Pârvan 4, Timișoara, 300223, Romania}

\author{Aritra Bandyopadhyay}
\email{aritra.bandyopadhyay@bitmesra.ac.in}
\affiliation{Department of Physics, West University of Timișoara, Bd. Vasile Pârvan 4, Timișoara, 300223, Romania}
\affiliation{Department of Physics, Birla Institute of Technology, Mesra, Jharkhand, 835215, India}

\author{Victor E. Ambruș}
\email{victor.ambrus@e-uvt.ro}
\affiliation{Department of Physics, West University of Timișoara, Bd. Vasile Pârvan 4, Timișoara, 300223, Romania}

\date{\today}

\begin{abstract}
    Dileptons (lepton-antilepton pairs) are considered to be an important observable, in the context of studying the characteristics of quark gluon plasma (QGP). Historically the Dilepton Production Rate (DPR) is expressed in terms of the thermal expectation value of the current-current correlator \cite{McLerran:1984ay} or the imaginary part of the photon self-energy \cite{Weldon:1990iw}. Evaluation of DPR involves contraction of two rank-2 tensors: the Photonic Tensor and the Leptonic Tensor. To account explicitly for individual polarisation states, we express the rate as a function of the local rest frame lepton and antilepton spin vector \cite{greiner_qed}. We find that lepton–antilepton pairs with opposite spin orientations are produced more abundantly than pairs with aligned spins. This asymmetry in the production rates becomes increasingly pronounced with increasing lepton mass. Even though our formalism defines the spin vector only for massive particles, we show that the massless limit for the rate can be taken smoothly.

    \textbf{Keywords:} dilepton production rate, spin-polarisation, quark gluon plasma.
\end{abstract}

\maketitle

\section{Introduction}
The study of many-particle systems, particularly the strongly interacting QCD medium in heavy-ion collisions (HIC), remains a central theme in high-energy physics. Medium properties are encoded in correlation functions (CFs) and their spectral representations, which determine key observables like the dilepton production rate (DPR). In particular, dileptons in the intermediate invariant mass range are of prime interest, as they carry uncontaminated information from the quark-gluon plasma (QGP) stage. 

In most previous works on dileptons, the lepton pairs are considered to be unpolarised. Recently, there have been studies on the effects of the magnetic field \cite{Bandyopadhyay:2017raf} and of acceleration \cite{Bandyopadhyay:2025evc}, which create an inherent anisotropy in the medium and may affect leptons and antileptons of different spin configurations differently. This work is a stepping stone to that direction, where we consider leptons and antileptons of arbitrary spin coming from a static medium (no acceleration or magnetic field). 

A slight clarification is needed, as recently there were works such as \cite{He:2026nct}, where the term ``dilepton polarisation'' has been used to refer to the polarisation of the virtual photon. In our work, we consider the polarisations (or spins) of the produced lepton-antilepton pair. In what follows, we discuss the formalism (Section 2), explore the results (Section 3) and describe our conclusions (Section 4).

\section{Formalism}

We consider a thermalised QGP in its local rest frame and focus on the process $I\to l(P_1)\bar{l}(P_2) + F$, where the lepton pair ($l\bar{l}$) is produced via a virtual photon. Following the standard approach~\cite{McLerran:1984ay,Weldon:1990iw}, the thermally averaged dilepton multiplicity factorises as
\begin{equation}
    dN = e_0^2 ~L_{\mu\nu}~\mathcal{M}^{\mu\nu}~dP_1\, dP_2,
    \label{dilepton_multiplicity_2}
\end{equation}
with $e_0$ the elementary charge and $dP_i = d^3p_i/[(2\pi)^3 E_i]$. The leptonic part $L_{\mu\nu}$ is
\begin{align}
    L_{\mu\nu} = \frac{1}{4} \bar{u}(S_1,P_1) \gamma_\mu v(S_2,P_2) \bar{v}(S_2,P_2) \gamma_\nu u(S_1,P_1)
\end{align}
and the photonic part $\mathcal{M}^{\mu\nu}$, obtained by performing the thermal average with density matrix $\hat{\rho}=e^{-\beta\hat{H}}$ and applying the KMS condition, yields~\cite{Weldon:1990iw}
\begin{align}
    \mathcal{M}^{\mu\nu} = 2\pi\,\Omega\,e^{-\beta\omega}\,\rho^{\mu\nu},
    \label{Mmunu_final}
\end{align}
where $\Omega$ is the space-time volume and $\rho^{\mu\nu}$ is the photon spectral function,
\begin{align}
    \rho^{\mu\nu} \equiv -\frac{1}{\pi}\frac{e^{\beta\omega}}{e^{\beta\omega}-1}\,\frac{e_e^2}{Q^4}\,\mathrm{Im}\!\left[C^{\mu\nu}\right].
    \label{eq:photon_spec_static}
\end{align}
Here, $C^{\mu\nu}$ is the photonic current-current correlator (related to the photon propagator via the Dyson--Schwinger equation), $e_e$ is the effective electric charge, $\omega = E_1+E_2$ and $Q^\mu = P_1^\mu + P_2^\mu$. Thus, $Q^\mu=(\omega,\vec{q})$ and $ Q=\sqrt{\omega^2-\left|\vec{q}\right|^2}$. The differential dilepton production rate (DPR) then reads
\begin{align}
    \frac{dN}{d^4X\,d^4Q} = \frac{\alpha}{8\pi^4}\,e^{-\beta\omega}\,\rho^{\mu\nu} I_{\mu\nu},
    \label{dpr_d4q_1}
\end{align}
where $\alpha = e_0^2 / 4\pi$ is the fine structure constant and the general leptonic tensor $I_{\mu\nu}$ reads
\begin{align}
    I_{\mu\nu} = \int\frac{d^3p_1}{E_1}\int\frac{d^3p_2}{E_2}~\delta^4(P_1+P_2-Q)\, L_{\mu\nu}
    \label{imunu_defn}
\end{align}

\subsection{Polarised leptonic tensor and phase-space integral}
\label{sec:polarised}

We now compute the polarised leptonic tensor $I^s_{\mu\nu}$ within a unified framework. The spin state of each lepton is specified by a unit three-vector $\vec{s}_i$ in the particle rest frame, whose Lorentz-covariant extension is~\cite{greiner_qed}
\begin{align}
    S^\mu=\left(\frac{\vec{p} \cdot\vec{s}}{m_l},~
    \vec{s} + \frac{(\vec{p}\cdot\vec{s})\,\vec{p}}{m_l(E+m_l)} \right), \qquad S^2=-1,\quad P\cdot S=0.
    \label{def_s}
\end{align}
where $m_l$ is the lepton mass. Note that $S^\mu$ requires the existence of a rest frame and is therefore only well-defined for massive leptons. The spin sums can be replaced by spin-projection operators~\cite{Fearing:1972pt},
\begin{align}
    u(P,S)\bar{u}(P,S)&=(\slashed{P}+m_l)\frac{1+\gamma^5\slashed{S}}{2}, \nonumber\\
    v(P,S)\bar{v}(P,S)&=(\slashed{P}-m_l)\frac{1+\gamma^5\slashed{S}}{2}.
\end{align}
To evaluate the polarised phase-space integral $I^s_{\mu\nu}$, we first perform a Lorentz boost on both sides of Eq.~\eqref{imunu_defn} ($I^s_{\mu\nu} = \Lambda_\mu^{~\alpha} \Lambda_\nu^{~\beta} \tilde{I}^s_{\mu\nu}$) to the centre of mass frame of the lepton-antilepton pair, such that $Q^\mu = \Lambda^\mu_{~\alpha} \tilde{Q}^\alpha$ with $\tilde{Q}^\alpha=Q\delta_0^{~\alpha}$. The three-momentum component of 
the delta function replaces $P_2$ by $\tilde{P}_1 = (E_1, -\vec{p}_1)$ and the energy component replaces $E_1$ by $Q/2$. Azimuthal angle integration is done using the following rules:
\begin{align}
    \int d\Omega &= 4\pi, & 
    \int d\Omega~ p_i p_j &= -\frac{4\pi}{3}p^2 g_{ij}, &
    \int d\Omega~ p_i p_j p_j p_k &= \frac{4\pi}{15} p^4 (g_{ij}g_{kl} + g_{ik}g_{jl} + g_{il}g_{jk}),
\end{align}
with $p=\sqrt{Q^2/4-m_l^2}$. The angular integrals over an odd number of spatial components $p_i$ vanish. Finally, the results are boosted back to the lab frame, leading to the final, Lorentz-covariant expression below (the detailed evaluation will be presented in \cite{Kundu:2026}):
\begin{align}
    I^{s}_{\mu\nu} = \left[\frac{\pi B_l}{6} - A_1 (\vec{s}_1\cdot\vec{s}_2)\right] (Q_\mu Q_\nu - Q^2 g_{\mu\nu})+ A_2Q^2(S^Q_{1\mu}S^Q_{2\nu}+S^Q_{2\mu}S^Q_{1\nu}).
    \label{lf_polarised}
\end{align}
In the above, $S^{Q\mu}_{i}$ denotes the spin four-vector \eqref{def_s} evaluated with $P^\mu$ replaced by $Q^\mu$, namely
\begin{align}
    S^{Q\mu}_{1} &= \left(\frac{\vec{q}\cdot\vec{s}_1}{Q},
    \vec{s}_1 + \frac{(\vec{q}\cdot\vec{s}_1)\vec{q}}{Q(\omega+Q)} \right), &
    S^{Q\mu}_{2} &= \left(\frac{\vec{q}\cdot\vec{s}_2}{Q},
    \vec{s}_2 + \frac{(\vec{q}\cdot\vec{s}_2)\vec{q}}{Q(\omega+Q)} \right),
    \label{new_S_def}
\end{align}
while the dimensionless kinematic coefficients are
\begin{align}
    B_l(m_l, Q) &= \sqrt{1 - \frac{4m_l^2}{Q^2}}\left(1 + \frac{2m_l^2}{Q^2}\right),  \nonumber\\
    A_1(m_l, Q) &= -\frac{4\pi}{15}\sqrt{1-\frac{4m_l^2}{Q^2}}\left(2+ \frac{2m_l}{Q} + \frac{3m_l^2}{Q^2}\right),
    \nonumber\\
    A_2(m_l, Q) &=  -\frac{\pi}{15}\sqrt{1-\frac{4m_l^2}{Q^2}}\left(7+ \frac{12m_l}{Q} + \frac{8m_l^2}{Q^2}\right).
    \label{eq:A_coeffs}
\end{align}
Polarisation introduces the new tensor structure $S^Q_{1\mu}S^Q_{2\nu}+S^Q_{2\mu}S^Q_{1\nu}$, encoding spin--spin correlations between the lepton-antilepton pair. From now on, we will drop the superscript $Q$, understanding that $S_1^{~\mu}$ and $S_2^{~\mu}$ refer to the quantities in Eq.~\eqref{new_S_def}.

\subsection{Polarised dilepton production rate}
Using the photon spectral function in Eq. \eqref{eq:photon_spec_static} for $N_f=2$, and $e_e^2 = \frac{1}{2}(e_u^2 + e_d^2) = \frac{5}{18} e_0^2$, the polarised dilepton 
production rate reads,
\begin{align}
    \textrm{DPR}_{\textrm{polarised}}=\frac{dN^s}{d^4X\,d^4Q} = -\frac{5\alpha^2}{36\pi^4}\frac{n_B(\omega)}{Q^4}\,\mathrm{Im}[C^{\mu\nu}]\,I^s_{\mu\nu},
\end{align}
with $n_B(\omega)=(e^{\beta\omega}-1)^{-1}$ the Bose--Einstein distribution. Since current conservation implies $Q_\mu\,\mathrm{Im}[C^{\mu\nu}]=0$, the terms containing $Q_\mu Q_\nu$ in Eq.~\eqref{lf_polarised} do not contribute, and the rate becomes
\begin{align}
    \textrm{DPR}_{\textrm{polarised}} = \frac{5\alpha^2}{36\pi^4}\frac{n_B(\omega)}{Q^2}\!\left[\!\left(\frac{\pi}{6}B_l
    -A_1(\vec{s}_1\cdot\vec{s}_2)\right) \mathrm{Im}[C^\mu{}_\mu] -2A_2~\mathrm{Im}[C^{\mu\nu}S_{1\mu}S_{2\nu}]\right].
\end{align}
The trace $\mathrm{Im}[C^\mu{}_\mu]$ is known from the unpolarised case \cite{Greiner:2010zg},
\begin{align}
    \mathrm{Im}[C^\mu{}_\mu] = \frac{N_c N_f}{2\pi q\beta}(Q^2+2m^2)\log\!\left[\frac{\cosh(\beta\omega_+/2)}{\cosh(\beta\omega_-/2)}\right],
\end{align}
with $\omega_\pm = \frac{1}{2}\left(\omega \pm |\vec{q}|\sqrt{1-4m^2/Q^2}\right)$ and $m$ being the quark mass. The evaluation of $\mathrm{Im}[C^{\mu\nu}S_{1\mu}S_{2\nu}]$ (along with that of $I^s_{\mu\nu}$) will be presented in detail in \cite{Kundu:2026}. In this work, we only give the final results 
and discuss their consequences in the following section.

\section{Results and Discussions}
To keep the evaluation of $\mathrm{Im}[C^{\mu\nu}S_{1\mu}S_{2\nu}]$ simple, we take the $z$ axis of the laboratory frame along the momentum of the virtual photon, such that $\vec{q}=q\hat{z}$. The final expression is: 
\begin{align}
    \mathrm{Im} &[C^{\mu\nu}S_{1\mu}S_{2\nu}] = \frac{N_cN_f}{2\pi q}\left\{\frac{1}{2q}(S_{10}S_{23}+S_{20}S_{13})(2\omega Y_2 - Q^2 Y_1) -S_{10}S_{20}Y_2 \right. \nonumber\\
    &-\frac{1}{2}(S_{11}S_{21}+S_{12}S_{22})(Y_2-m^2Y_0) + \frac{1}{2q^2}(S_{11}S_{21}+S_{12}S_{22}-2S_{13}S_{23})\nonumber\\
    &\left. \times(\omega^2Y_2-\omega Q^2Y_1+\frac{Q^4}{4}Y_0) -\frac{Q^2}{2\beta} (\vec{s}_1\cdot\vec{s}_2)\log\!\left[\frac{\cosh(\beta\omega_+/2)}{\cosh(\beta\omega_-/2)}\right]\right\},
\end{align}
where $S_{i0}$ and $S_{ij}$ ($i = 1,2$ and $j=1,2,3$) are the temporal and spatial components of $S_i^\mu$, and the energy integrals are defined as
\begin{align}
    Y_n = \int_{\omega_-}^{\omega_+}dE_p~E_p^n\!\left(1-n_F(E_p)-n_F(\omega-E_p)\right), \quad n=0,1,2.
\end{align}
Together, these results give the complete polarised dilepton production rate for a QGP in thermal equilibrium.

\begin{figure*}[t]
    \centering
    \begin{tabular}{cc}
    \includegraphics[width=.45\linewidth]{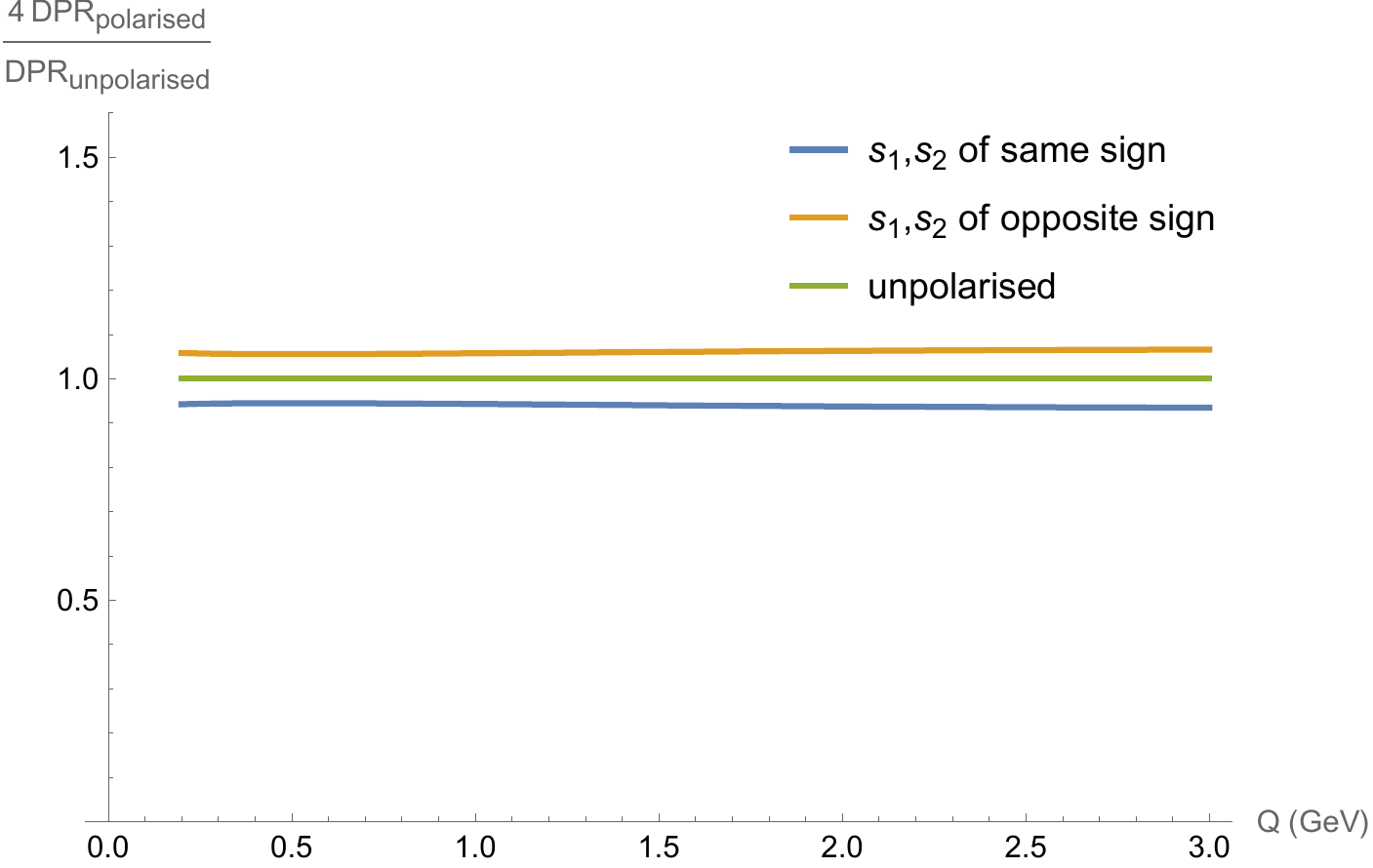} &
    \includegraphics[width=.45\linewidth]{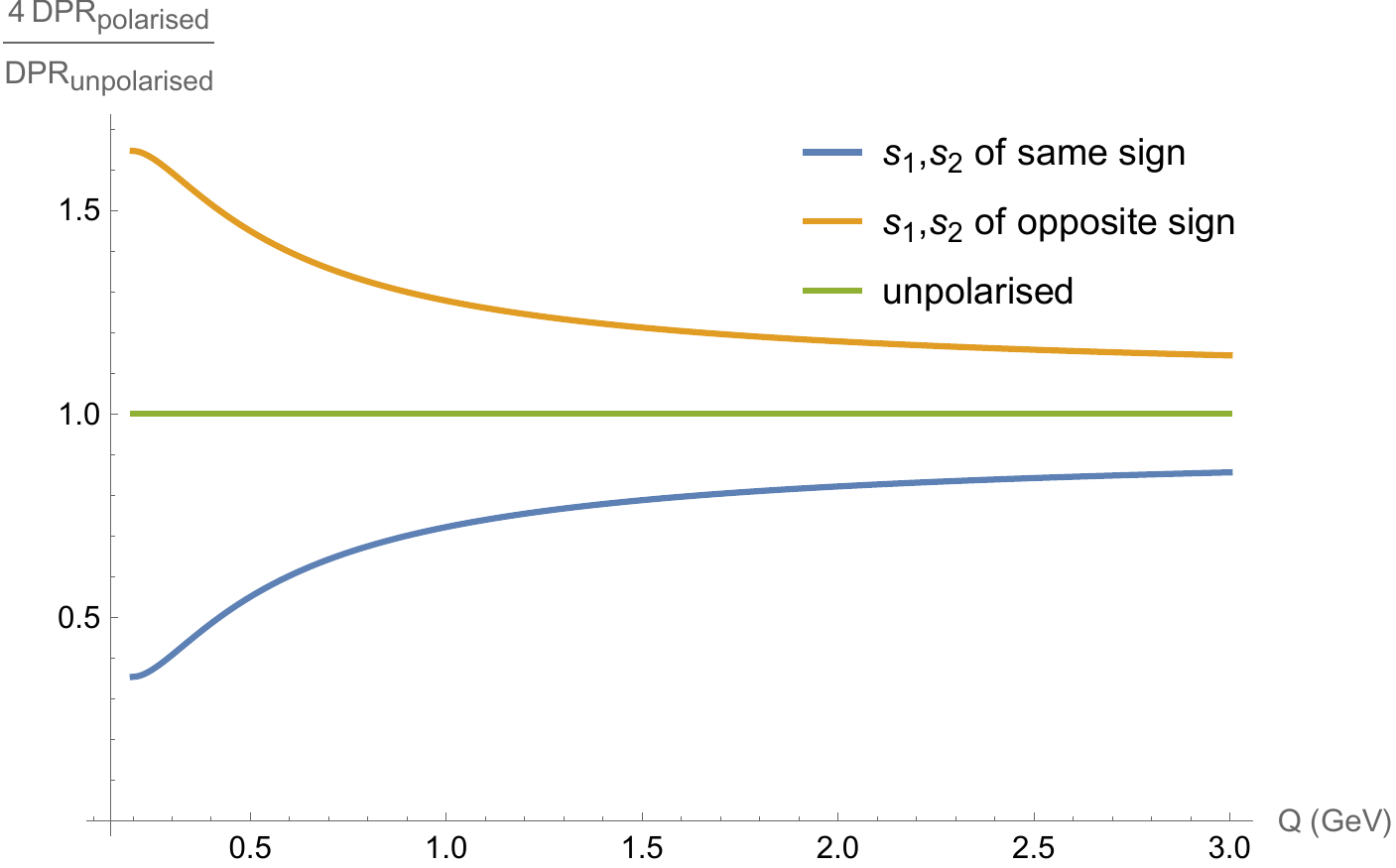}
    \end{tabular}
    \caption{Polarised (along z-direction) dilepton production rates are shown as ratios to the unpolarised rate (with a factor of $4$ included) for electrons ($m_l \simeq 0.5$ MeV, left panel) and muons ($m_l \simeq 0.1$ GeV, right panel). We employed $T=0.4$ GeV, $\vec{q}=0.6$ GeV and massless quarks ($m = 0$).}
    \label{fig:dpr-polarised}
\end{figure*}

\begin{figure}[htbp]
    \centering    \includegraphics[width=0.6\linewidth]{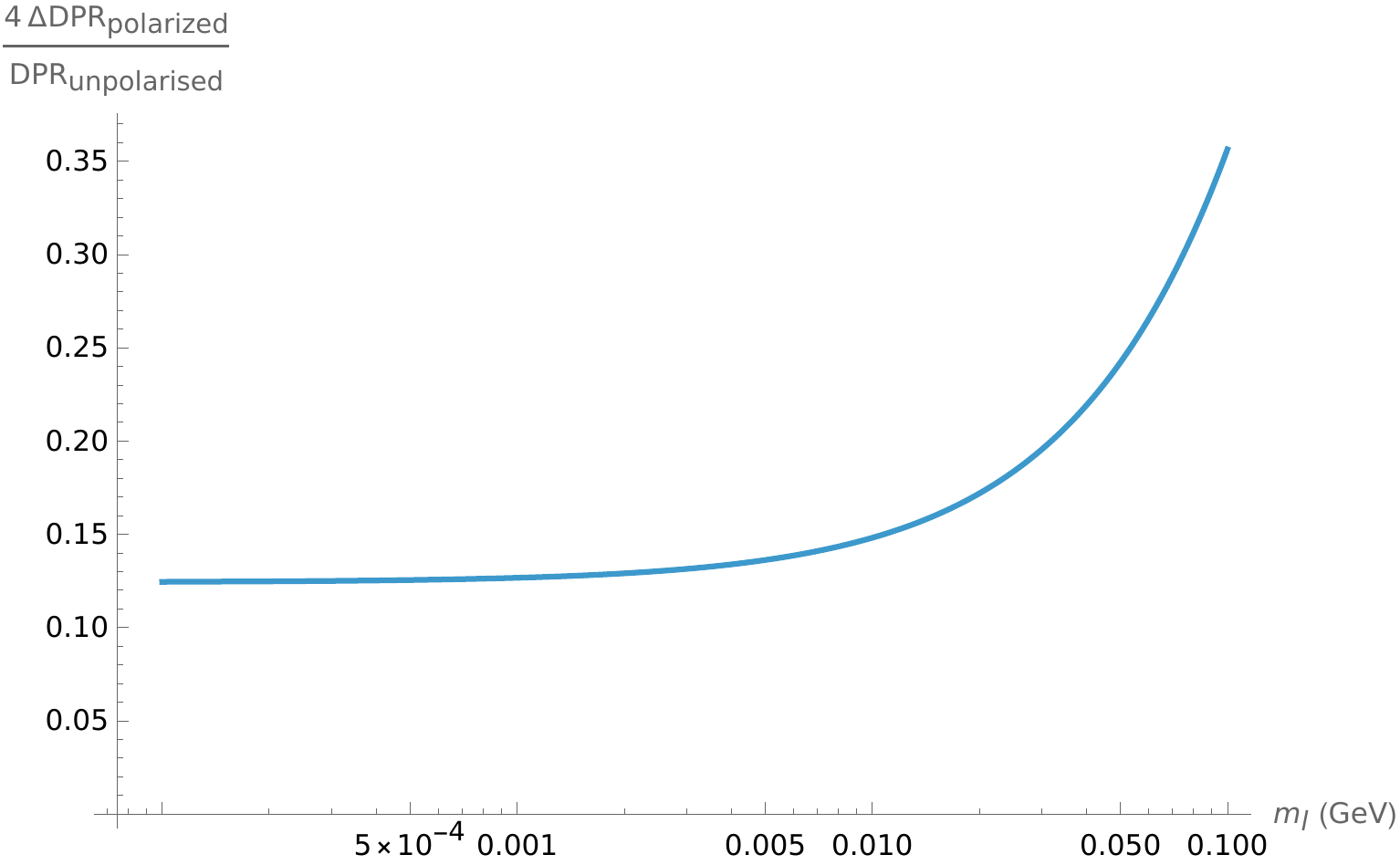}
    \caption{Variation of the split with respect to lepton mass ($m_l$) for $T=0.4$ GeV, $\vec{q}=0.6$ GeV, $Q=2.0$ GeV and massless quarks ($m = 0$).}
    \label{fig:dpr-polarised-Q2}
\end{figure}

To perform a quantitative analysis of the DPR, we now consider that the lepton pair is polarised along the $z$ direction, i.e., $\vec{s}_1=s_1\hat{z}$ and $\vec{s}_2=s_2\hat{z}$, with $s_1,s_2=\pm 1$. We also neglect the quark masses, $m = 0$. We find opposite polarisation effects for same-spin and opposite-spin lepton-antilepton pairs (see Fig. \ref{fig:dpr-polarised}). For the same-spin case, the rate is reduced, while for opposite spins, it is increased. We also see that, with increasing lepton mass, polarisation effect also increases (see Fig. \ref{fig:dpr-polarised-Q2}). Thus, the difference in DPR is more profound for muons compared to electrons. It is also interesting that, although the spin four-vector is not defined for massless dileptons, the formalism still works at vanishing mass and we get finite shifts in the DPR (see the left tail in Fig. \ref{fig:dpr-polarised-Q2}).

\section{Conclusions}
By considering the individual spin orientations of the lepton and antilepton using the spin projection operator, we have found different yields for similarly and oppositely polarised dileptons. A more detailed computation, including intermediate steps and extended physical interpretations, will be presented in \cite{Kundu:2026}. Possible follow-ups include making our findings compatible for experimental verification and incorporating magnetic field and/or acceleration of the medium. Such investigations are currently in preparation.

\section*{Acknowledgments}
This work was funded by the EU’s NextGenerationEU instrument through the National Recovery and Resilience Plan of Romania - Pillar III-C9-I8, managed by the Ministry of Research, Innovation and Digitization, within the project entitled ``Facets of Rotating Quark-Gluon Plasma'' (FORQ), contract no.~760079/23.05.2023 code CF 103/15.11.2022.


\begin{thebibliography}{99}

\bibitem{McLerran:1984ay}
L. D. McLerran and T. Toimela, {\it Photon and Dilepton Emission from the Quark - Gluon Plasma: Some General Considerations}, Phys. Rev. D 31, 545 (1985).

\bibitem{Weldon:1990iw}
H. A. Weldon, {\it Reformulation of finite temperature dilepton production}, Phys. Rev. D 42, 
2384 (1990).

\bibitem{Bandyopadhyay:2017raf}
A. Bandyopadhyay and S. Mallik, {\it Effect of magnetic field on dilepton production in a hot plasma}, Phys. Rev. D, 95 (7) (2017) 074019 

\bibitem{Bandyopadhyay:2025evc}
A. Bandyopadhyay, M. Kundu, V.E. Ambrus and M.N. Chernodub, {\it Signatures of local acceleration of quark-gluon plasma in the dilepton production}, J. Subatomic Part.
Cosmol. 5 (2026) 100270 

\bibitem{greiner_qed}
W. Greiner and J. Reinhardt, {\it Quantum Electrodynamics, Theoretical Physics} (Springer, Berlin, Heidelberg, 2009). 

\bibitem{Fearing:1972pt}
H. W. Fearing and R. R. Silbar, {\it Method for expressing dirac spinor amplitudes in terms of invariants and application to the calculation of cross-sections}, Phys. Rev. D 6, 471 
(1972).

\bibitem{Kundu:2026}
M. Kundu, A. Bandyopadhyay and V. E. Ambrus, {\it In preparation}. 

\bibitem{He:2026nct}
H. He, B. Hou, X. Wang, M. Wei, {\it Thermal Dilepton Polarization under Rotation or Magnetic Field in Heavy-ion Collisions}, arxiv: 2607.11634. 

\bibitem{Greiner:2010zg}
C. Greiner, N. Haque, M. G. Mustafa, M. H. Thoma, {\it Low Mass Dilepton Rate from the 
Deconfined Phase}, Phys.Rev.C 83 (2011) 014908.

\end{thebibliography}
\end{document}